\documentclass[preprint,12pt]{elsarticle}

\usepackage{graphicx,amsmath,amssymb,amsfonts,booktabs,xcolor}
\usepackage{hyperref}
\providecommand{\doi}[1]{\href{https://doi.org/#1}{\nolinkurl{#1}}}

\journal{Current Applied Physics}

\begin{document}

\begin{frontmatter}

\title{High-Resolution Estimation of Optical Spectra from Short-Time RT-TDDFT Data Using SVD-ESPRIT}
\author[hosei]{Yasunari Zempo\corref{cor1}}
\ead{zempo@hosei.ac.jp}
\author[hosei]{Satoru S. Kano}
\cortext[cor1]{Corresponding author}

\affiliation[hosei]{organization={Computer and Information Sciences, Hosei University},
            addressline={3-7-2 Kajino},
            city={Koganei},
            postcode={184-8584},
            state={Tokyo},
            country={Japan}}

\begin{abstract}
In real-time time-dependent density functional theory (RT-TDDFT), the resolution of optical spectra obtained by the Fourier transform (FT) is limited by the finite propagation time. We apply ESPRIT, which exploits the rotational invariance of the signal subspace obtained by singular value decomposition (SVD), to short-time dipole responses. The excitation energies and damping rates are obtained from the one-step time shift of the subspace by total least squares, and the amplitudes by least-squares fitting. Since the lines are well separated, each can be given the width of its own damping rate. The retained rank must be chosen appropriately: if too small, lines disappear or merge; if too large, noise is taken up as spurious lines. The rank needed depends on the energy range of interest, and the choice is checked by the reproduction of the original dipole moment, which is limited by the data length. ESPRIT and the FT are applied to the same data. For ethylene and the acenes from benzene to tetracene, ESPRIT with 5000 steps reproduced the lowest bright lines of a 20000-step FT reference within 0.01 eV. In the $y$ component of ethylene, two lines 0.62 eV apart were separated by ESPRIT (rank 256) with 4000 and 5000 steps, whereas the FT required 6000. The resolution has a lower limit set by noise, which hardly depends on the rank. When two lines with a known spacing were added to the actual response, ESPRIT with 5000 steps separated lines 0.11 eV apart, which is close to this limit, whereas the FT required 0.68 eV. With 1000 steps, the lowest bright line was found within 0.09 eV, but not reliably at all ranks, and close lines were not separated.
\end{abstract}


\end{frontmatter}

\section{Introduction}\label{sec:intro}
Optical spectra are basic information for understanding the electronic excited states of molecules and for evaluating photofunctional materials. In the analysis of the electronic transitions related to absorption and emission, it is important to obtain the excitation energies and transition strengths properly. Time-dependent density functional theory (TDDFT) is a theory that describes the time-dependent response of an electronic system~\cite{runge1984}, and real-time TDDFT (RT-TDDFT) directly computes the time evolution of a system excited by an external field~\cite{yabana1996}. In this study, we treat the frequency estimation of the dipole time series, which is the basis of the analysis of the optical response, and take as the test case the absorption response obtained by applying a weak perturbation to the ground state. To obtain emission spectra, the preparation of the excited state and the corresponding observable must be defined separately.

The calculation of spectra by RT-TDDFT consists of two steps. First, the dipole moment is recorded from the time evolution of the system under an external field. Second, the resulting time series is analyzed to obtain the response in the frequency domain. The Fourier transform (FT) is usually used in the second step, but observation over a finite time gives rise to peak widths and spectral leakage. Since a typical measure of the frequency resolution is inversely proportional to the observation time $T$, a long time evolution is needed to identify weak transitions or closely spaced peaks. Therefore, extracting the oscillatory components from an already obtained short-time response leads to a reduction of the computational cost.

We have been working on this problem by treating the dipole moment as a time series. Toogoshi et al.\ introduced Burg's maximum entropy method (MEM) and, for ethylene and the fluorene octamer, obtained a resolution comparable to that of the FFT from half the number of time steps~\cite{toogoshi2014}. At the same time, they showed that the choice of the maximum lag of the autocorrelation is important, and that an excessive lag can produce spurious peaks and splitting. Singular spectrum analysis (SSA), which extracts the principal components of the trajectory matrix by singular value decomposition (SVD), was then applied to separate the dominant oscillations and suppress noise~\cite{tani2025arxiv,tani2024jccj}. Building on it, we performed an analysis based on dynamic mode decomposition (DMD) to obtain oscillation frequencies and strengths from a short-time dipole response~\cite{tani2025,tani2026dmd}. A shortening of the time evolution by combining transition dipole decomposition with Pad\'e approximants has also been reported~\cite{bruner2016}.

Other approaches to the same problem have been reported. Hauge et al.\ fitted the short dipole moment of real-time electronic-structure calculations with a sum of functions and extrapolated it in time~\cite{hauge2023}. Compressed sensing recovers a spectrum from fewer time steps by assuming that it consists of few lines~\cite{andrade2012}. Kick et al.\ pointed out that this assumption fails for large molecules, whose spectra contain many lines, and combined a short time evolution with an approximate frequency-domain calculation~\cite{kick2024}. Filter diagonalization, which extracts damped oscillations from a short signal by diagonalizing a small matrix within a chosen frequency window, has also been applied to the dipole response of real-time TDDFT~\cite{wang2007}. ESPRIT has also been applied to real-time data of quantum systems: Shee et al.\ obtained absorption spectra from short dipole autocorrelation functions computed by configuration interaction~\cite{shee2025}, and Erpenbeck et al.\ used it to represent real-time data compactly and to extrapolate them to long times~\cite{erpenbeck2026}. The matrix pencil method~\cite{hua1990} is closely related to ESPRIT, and the resolution limit of ESPRIT has been analyzed mathematically~\cite{li2020}.

In this study, we introduce ESPRIT (estimation of signal parameters via rotational invariance techniques), which exploits the rotational invariance of the signal subspace, into the time-series analysis of RT-TDDFT~\cite{roy1989}. The signal subspace is extracted from the SVD of a Hankel matrix, and the excitation frequencies are estimated from its relation under a one-step time shift. Furthermore, taking into account that both submatrices before and after the shift contain errors, we use a formulation based on total least squares (TLS)~\cite{golub1980}. We use ESPRIT and TLS because they give flexibility for improving the accuracy: the extraction of the subspace and the solution of the shift relation are separate steps, so that the window width, the rank, and the way the shift relation is solved can be chosen independently. The purpose of this study is twofold: to show that ESPRIT, as another use of the SVD, reproduces the analysis we have carried out with DMD, when the rank is chosen appropriately, and to show, for each result, the rank and window width with which it is obtained, including the resolution of closely spaced lines as a function of the data length. The new points of this study are the application of ESPRIT to the dipole response of RT-TDDFT, the amplitude fit that retains the estimated damping rates under the condition that the induced dipole vanishes at $t=0$, and a systematic measurement of the resolution, in which two lines with a known spacing are added to the actual response and the result is compared with the limit set by noise.

All methods of this kind have a parameter that sets the number of retained components, and the result depends on it. In the MEM analysis, it was the autocorrelation lag, and an excessive lag produced spurious peaks~\cite{toogoshi2014}. In the subspace methods, it is the rank. If the rank is too small, lines disappear or merge, because the lines that do not fit into the signal subspace are not represented; if it is too large, noise and numerical error are taken up as spurious lines. The rank must therefore be chosen appropriately, and the window width must be large enough to allow it. The rank needed depends on the energy range of interest, since the SVD orders the components by their power in the dipole moment, not by their oscillator strength. The check is the dipole moment itself, the quantity computed by RT-TDDFT: the rank must at least reach the point where the reproduction of the original time series stops improving, and the reproduction that can be reached is limited by the data length. We give this procedure (Section~\ref{sec:hankel}) and state, for each result, the rank and the reproduction with which it is obtained. A resolution attained for an isolated pair of lines is not necessarily attained within an actual response that contains many other lines. We therefore measure the resolution by adding two lines with a known spacing to the actual response and varying the rank, and compare it with the limit set by noise, obtained from two model lines with white noise. Two elements of the formulation are relevant. The damping rates are retained in the amplitude fit, so that each line has the width of its estimated damping rate rather than a width set by the observation time. Since ESPRIT separates the lines more finely than the FT, each line can be given its own width, and the spectrum is obtained as a continuous curve instead of the sticks used in our DMD analysis. The shift relation is solved by TLS, so that neither of the two submatrices is treated as error free; its effect relative to LS is examined with model signals and with the molecular data.

Section~\ref{sec:methods} describes the RT-TDDFT response and the formulation of SVD-ESPRIT. Section~\ref{sec:results} shows that the application to ethylene and the acenes gives the same excitation energies as the long-time reference, and examines how the resolution of two closely spaced lines depends on the data length and the rank; the limits of applicability and the computational cost are also discussed. Section~\ref{sec:conclusion} gives the conclusions.

\section{Methods}\label{sec:methods}
In this section, after presenting the relation for obtaining the optical spectrum from the dipole response, we describe in turn the Hankel embedding, the SVD, the frequency estimation based on rotational invariance, and the amplitude fitting.
\subsection{Dipole response in RT-TDDFT}\label{sec:rt}
Atomic units are used below unless otherwise stated. The occupied orbitals $\psi_a(\mathbf r,t)$ obey the time-dependent Kohn--Sham equation,

\begin{align}
i\frac{\partial\psi_a}{\partial t}&=H_{\rm KS}(t)\psi_a,\label{eq:ks}\\
H_{\rm KS}(t)&=-\frac12\nabla^2+V_{\rm ion}^{\rm ps}+V_{\rm H}[\rho]+V_{\rm xc}[\rho]+V_{\rm ext}(t).\nonumber
\end{align}
\noindent
Here, $V_{\rm ion}^{\rm ps}$, $V_{\rm H}$, and $V_{\rm xc}$ are the ionic pseudopotential, the Hartree potential, and the exchange-correlation potential, respectively. After the ground state is obtained, a weak impulsive external field $E_\xi(t)=k\delta(t)$ is applied in the direction $\xi$. Here $k$ is the time integral of the electric field and differs from the amplitude of a static field. We use the sign convention in which the coupling between the external field and the dipole is $-\mu_\xi E_\xi$, and define the induced dipole as $\tilde\mu_\xi(t)=\mu_\xi(t)-\mu_\xi(0)$. The polarizability of the causal response and the oscillator strength distribution are given by~\cite{yabana1996}

\begin{align}
\alpha_\xi(\omega)&=\frac{1}{k}\lim_{\eta\to0^+}\int_0^\infty\tilde\mu_\xi(t)e^{(i\omega-\eta)t}\,dt,\label{eq:alpha}\\
S(\omega)&=\frac{2\omega}{\pi}\operatorname{Im}\bar\alpha(\omega),\qquad
\bar\alpha=\frac{\alpha_x+\alpha_y+\alpha_z}{3}.\label{eq:strength}
\end{align}
\noindent
Here $\eta$ is a positive infinitesimal that makes the integral converge: $e^{-\eta t}$ removes the contribution from $t\to\infty$, and the limit $\eta\to0^+$ is taken after the integration. Equation~\eqref{eq:alpha} follows from linear response. The induced dipole is $\tilde\mu_\xi(t)=\int_{-\infty}^{t}\alpha_\xi(t-t')E_\xi(t')\,dt'$, so that in the frequency domain $\tilde\mu_\xi(\omega)=\alpha_\xi(\omega)E_\xi(\omega)$. The impulsive field contains all frequencies with the same weight, $E_\xi(\omega)=k$, and the polarizability is therefore the Fourier transform of the induced dipole divided by $k$. A single time evolution thus gives the response at all frequencies.

When the responses in a specific direction are compared, the corresponding component is used instead of the averaged polarizability. The excitation energy is $E=\hbar\omega$, where $\omega$ is the angular frequency. When time is expressed in $\mathrm{eV}^{-1}$, the convention $\hbar=1$ is used.

\subsection{Finite-time FT and signal model}\label{sec:model}
Let the samples be $x_n=\tilde\mu_\xi(n\Delta t)$, $n=0,\ldots,N$, where $N$ is the number of time steps. The length of the observation interval is $T=N\Delta t$. For finite data, the integral in Eq.~\eqref{eq:alpha} is taken over $0\le t\le T$, and the window function $w(t)=1-3(t/T)^2+2(t/T)^3$~\cite{yabana2006} used in our spectrum code is applied in place of $e^{-\eta t}$; all FTs in this paper are computed in this way, whereas ESPRIT is applied to $x_n$ without the window. $\Delta\omega\sim2\pi/T$ serves as a measure of the resolution, but it does not represent a strict lower bound on the error of individual frequency estimates. Zero padding and adding frequency evaluation points are operations that make the display finer; they do not increase the observation time itself.

In ESPRIT, the response is approximated by a finite number of exponential oscillations,

\begin{equation}
x_n=\sum_{j=1}^{r}c_jz_j^n+e_n,\qquad
z_j=\exp[(-\gamma_j+i\omega_j)\Delta t].\label{eq:model}
\end{equation}
\noindent
Here $e_n$ contains the numerical errors and the components that are not retained. Since complex-conjugate pairs appear for a real signal, when there are $p$ real oscillations with independent nonzero frequencies, the ideal rank is usually $r=2p$. A direct-current component, if present, is counted separately. Under the assumption of a finite sum of exponentials and its conditions, the estimation by ESPRIT from a single time series has been discussed~\cite{fannjiang2016}.

In Eq.~\eqref{eq:model}, $\gamma_j>0$ represents the damping of the oscillation, and a damped component gives a peak with a finite width in the frequency domain. For example, substituting $e^{-\gamma_jt}\sin(\omega_jt)$ into Eq.~\eqref{eq:alpha} gives, near $\omega\simeq\omega_j$,
\begin{equation}
\operatorname{Im}\alpha_\xi(\omega)\propto
\frac{\gamma_j+\eta}{(\omega-\omega_j)^2+(\gamma_j+\eta)^2},
\label{eq:lorentz}
\end{equation}
which is a Lorentzian line shape with half width at half maximum $\gamma_j+\eta$ (full width at half maximum $2(\gamma_j+\eta)$). In the FT, the width of a peak therefore receives overlapping contributions from the finite observation time ($\sim2\pi/T$), the window function $w(t)$, and the damping of the signal itself, and these cannot be distinguished. ESPRIT, which is applied without the window, estimates the damping rate $\gamma_j$ together with the frequency $\omega_j$ as a variable of Eq.~\eqref{eq:model}, so that the width due to the damping is obtained separately from the observation time. However, because the estimated $\gamma_j$ may also contain numerical dissipation and finite-time errors, its physical interpretation must be verified separately, as described in Section~\ref{sec:cost}.

\subsection{Hankel matrix and signal subspace}\label{sec:hankel}
Delay vectors containing $L$ points are arranged in order, and with $K=N-L+2$ the following matrix is formed:

\begin{equation}
X=\begin{pmatrix}
x_0&x_1&\cdots&x_{K-1}\\
x_1&x_2&\cdots&x_K\\
\vdots&\vdots&\ddots&\vdots\\
x_{L-1}&x_L&\cdots&x_N
\end{pmatrix}=U\Sigma V^{\rm H}.\label{eq:hankel}
\end{equation}
\noindent
Here the superscript $\mathrm H$ denotes the conjugate transpose. The singular values are arranged in descending order, and the leading $r$ left singular vectors are denoted by $U_s=U(:,1:r)$. The columns of $U_s$ are orthogonal, but each of them does not necessarily represent a single physical oscillation. The subspace of the exponential oscillations is represented by their linear combinations. The singular values order the components by their power in the dipole moment, whereas the spectrum $S(\omega)$ of Eq.~\eqref{eq:strength} weights them by their oscillator strengths. When the $j$th real oscillation in the dipole moment is written as $e^{-\gamma_jt}\{a_j\cos(\omega_jt)+b_j\sin(\omega_jt)\}$, its oscillator strength is
\begin{equation}
f_j=\frac{\omega_jb_j}{k},\label{eq:fj}
\end{equation}
which is the weight of the line in $S(\omega)$ (Section~\ref{sec:fit}). For the same strength, the amplitude $b_j$ of the dipole moment decreases as $1/\omega_j$, so that lines at higher energies carry less power and come later in this order.

The retained rank $r$ determines which components of the response are represented, and the rank to be used therefore depends on the energy range of interest: a strong line at low energy is represented at a small rank, whereas lines at higher energies, weak lines, and closely spaced lines need a larger one. If $r$ is too small, lines disappear or merge: the subspace is occupied by the strong components, so that weak lines and lines at higher energies disappear and closely spaced lines merge into one. If $r$ is too large, noise is taken up as spurious lines: the subspace also takes up components of noise and numerical error, which appear as lines, usually with large damping rates or small amplitudes. The rank is chosen between these two limits. As a guide, we use the cumulative contribution ratio of the squared singular values,

\begin{equation}
q_r=\frac{\sum_{j=1}^{r}\sigma_j^2}{\sum_{j=1}^{\min(L,K)}\sigma_j^2}.\label{eq:rank}
\end{equation}
\noindent
When $q_r$ is already close to unity, a further increase of the rank mainly takes up noise. The decisive criterion, however, is the dipole moment itself, which is the quantity computed by RT-TDDFT. The response $x_{\rm fit}$ reconstructed from the estimated lines (Section~\ref{sec:fit}) must reproduce the original time series, and we measure this by the relative residual over the analyzed interval,
\begin{equation}
\epsilon_x=\frac{\|x-x_{\rm fit}\|_2}{\|x\|_2}.\label{eq:epsx}
\end{equation}
As the rank is increased, $\epsilon_x$ decreases while the added components represent the signal, and it levels off when they only take up noise; the further components then appear as lines with large damping rates or small amplitudes and do not improve the reproduction. The rank at which $\epsilon_x$ levels off suffices for the strong components that dominate the time series; when the target lines lie at higher energies or are weak or closely spaced, a larger rank is used. In either case, we confirm that the target lines are stable around the chosen rank. Lines with damping rates much larger than those of the target lines, or that appear and disappear as the rank changes, are regarded as noise.

\begin{figure}[tbp]\centering
\includegraphics[width=\linewidth]{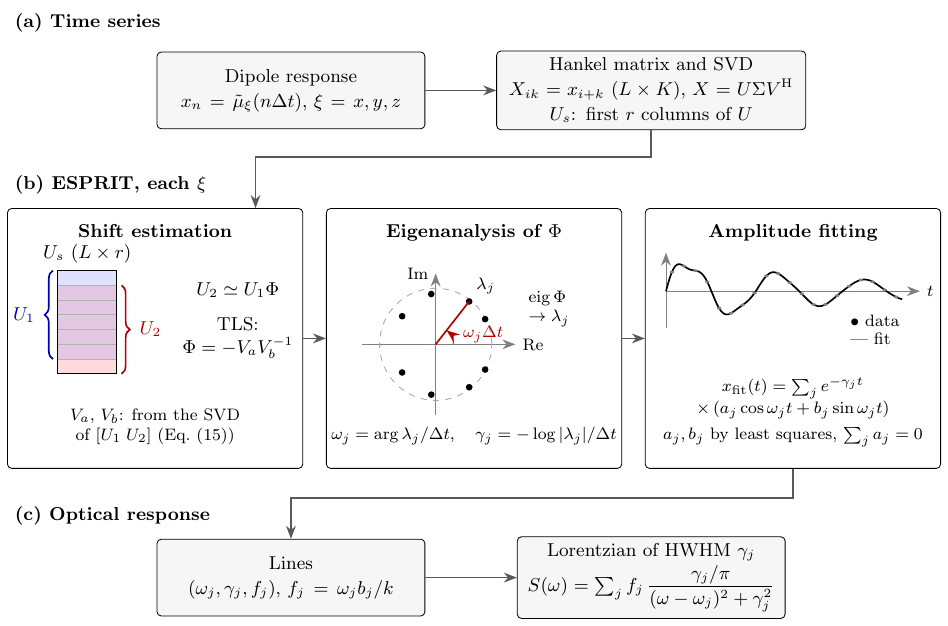}
\caption{Procedure of the analysis. (a) The dipole response of each component $\xi$ is embedded in the Hankel matrix $X$, and the signal subspace $U_s$ is obtained by SVD. (b) ESPRIT: $\Phi$ is estimated by TLS from $U_1$ and $U_2$, the matrices $U_s$ without its last and first rows (Eq.~\eqref{eq:tlsphi}); its eigenvalues $\lambda_j$ give $\omega_j$ and $\gamma_j$ (Eq.~\eqref{eq:freq}); and the amplitudes $a_j$ and $b_j$ are obtained by least squares with the constraint $\sum_ja_j=0$ (Eq.~\eqref{eq:fit}). (c) Each line is given the weight $f_j$ and a Lorentzian shape with half width $\gamma_j$ (Eq.~\eqref{eq:sfit}).}\label{fig:workflow}
\end{figure}

How far the response can be reproduced is limited by the data length. With $N$ steps, $L\simeq N/2$, and $L\ge2r+1$ for TLS (Section~\ref{sec:tls}), the largest rank is about $N/4$, whereas the number of lines in the response is set by the system and does not decrease when fewer steps are taken. When the response contains more lines than $N$ steps can determine, the part that cannot be held remains in $\epsilon_x$ and disturbs the estimation of the other lines (Sections~\ref{sec:resolution} and \ref{sec:cost}). In Section~\ref{sec:results}, the rank and $\epsilon_x$ are given for each result. Figure~\ref{fig:workflow} shows the overall flow of the analysis.

\subsection{Rotational invariance and LS-ESPRIT}\label{sec:ls}
Removing the last row and the first row of $U_s$, respectively, we form $U_1=U_s(1:L-1,:)$ and $U_2=U_s(2:L,:)$. For an ideal sum of exponentials, with the Vandermonde matrix $A$ whose elements are $A_{nj}=z_j^n$, $U_s$ can be written as $U_s=AB$ with some nonsingular matrix $B$. Since a one-row shift multiplies each component by $z_j$,

\begin{equation}
U_2=U_1\Phi,\qquad \Phi=B^{-1}\operatorname{diag}(z_1,\ldots,z_r)B.\label{eq:invariance}
\end{equation}
\noindent
Therefore, the eigenvalues of $\Phi$, denoted by $\lambda_j$, coincide with the $z_j$ of Eq.~\eqref{eq:model} in this ideal case. For finite data, this relation holds only approximately, and $\lambda_j$ are the estimates of $z_j$. Ordinary least squares (LS) fixes $U_1$ and solves

\begin{equation}
\Phi_{\rm LS}=\mathop{\rm argmin}_{\Phi}\|U_2-U_1\Phi\|_F^2=U_1^\dagger U_2,\label{eq:ls}
\end{equation}
\noindent
where $\dagger$ denotes the Moore--Penrose pseudoinverse. The angular frequencies and damping rates are obtained from the eigenvalues as

\begin{equation}
\omega_j=\frac{\arg\lambda_j}{\Delta t},\qquad
\gamma_j=-\frac{\log|\lambda_j|}{\Delta t}.\label{eq:freq}
\end{equation}
\noindent
The ordinary frequency is $\nu_j=\omega_j/(2\pi)$, and the two are distinguished. Frequency aliasing associated with sampling remains in ESPRIT as well. Also, $|\lambda_j|=1$ does not follow from the orthogonality of $U_s$.

Whether a line is determined is judged at this stage, from the estimated damping rate. The estimate contains numerical and finite-time errors, so that it can also be slightly negative when the damping is close to zero. A line is regarded as determined when its estimate lies between $-0.05$ and 0.05 eV. An estimate outside this range shows that the line is not determined reliably: a large positive value means a width due to unresolved components or noise, and a large negative value means a strongly growing component.

\subsection{Formulation of TLS-ESPRIT}\label{sec:tls}
The LS of Eq.~\eqref{eq:ls} regards $U_1$ as an error-free matrix and assigns all the residuals to the side of $U_2$. However, $U_1$ and $U_2$ are both formed by removing one row from the same $U_s$, and $U_s$ itself is affected by the finite length of the data and by numerical errors. It is therefore natural to consider that $U_1$ and $U_2$ contain errors of comparable size. TLS allows corrections to both matrices simultaneously and solves~\cite{golub1980,roy1989}

\begin{equation}
\min_{\Delta U_1,\Delta U_2,\Phi}\|[\Delta U_1\;\Delta U_2]\|_F^2
\quad\text{subject to}\quad (U_1+\Delta U_1)\Phi=U_2+\Delta U_2\label{eq:tls}
\end{equation}
\noindent
That is, $U_1$ and $U_2$ are modified together as little as possible so that the rotational invariance relation~\eqref{eq:invariance} holds exactly. Whereas LS minimizes only the residual on the side of $U_2$, TLS minimizes the combined size of the corrections to both matrices. In the error-free case, $\Delta U_1=\Delta U_2=0$, and the two coincide.

This problem reduces to a low-rank approximation of an augmented matrix. Let $m=L-1$ and let the augmented matrix be $C=[U_1\;U_2]\in\mathbb C^{m\times2r}$. Using the corrected augmented matrix $C+\Delta C$ with $\Delta C=[\Delta U_1\;\Delta U_2]$, the constraint of Eq.~\eqref{eq:tls} can be written as

\begin{equation}
(C+\Delta C)\begin{pmatrix}\Phi\\-I_r\end{pmatrix}=0.\label{eq:tlsconstraint}
\end{equation}
\noindent
Because the $r$ columns of the $2r\times r$ matrix on the left are linearly independent, the null space of $C+\Delta C$ is at least $r$-dimensional, and its rank is at most $r$. Therefore, Eq.~\eqref{eq:tls} becomes the problem of finding, among the corrections that modify $C$ into a matrix of rank at most $r$, the one with the smallest Frobenius norm. The matrix $C$ has $2r$ columns; we therefore assume $m\ge2r$, that is, $L\ge2r+1$, and take the singular value decomposition

\begin{equation}
C=Q\Sigma_C V_C^{\rm H}=\sum_{k=1}^{2r}\sigma_k(C)\,\mathbf q_k\mathbf v_k^{\rm H},\qquad
V_{\rm small}=V_C(:,r+1:2r)=\begin{pmatrix}V_a\\V_b\end{pmatrix}.\label{eq:tlssvd}
\end{equation}
\noindent
Here, the singular values $\sigma_1(C)\ge\cdots\ge\sigma_{2r}(C)$ are arranged in descending order, and $\mathbf q_k$ and $\mathbf v_k$ are the $k$th columns of $Q$ and $V_C$, respectively. $V_{\rm small}$ is the $2r\times r$ matrix formed by the $r$ right singular vectors on the smallest side, and its upper half $V_a$ and lower half $V_b$ are both $r\times r$ matrices. By the Eckart--Young theorem, the minimal correction is given by

\begin{equation}
\Delta C=-\sum_{k=r+1}^{2r}\sigma_k(C)\,\mathbf q_k\mathbf v_k^{\rm H},\qquad
\|\Delta C\|_F^2=\sum_{k=r+1}^{2r}\sigma_k(C)^2,\label{eq:tlscorr}
\end{equation}
\noindent
and the corrected matrix is the best rank-$r$ approximation of $C$, $C_r=C+\Delta C=[\widetilde U_1\;\widetilde U_2]$. Since the columns of $V_{\rm small}$ are orthogonal to $\mathbf v_1,\ldots,\mathbf v_r$,

\begin{equation}
C_rV_{\rm small}=0\quad\Longleftrightarrow\quad
\widetilde U_1V_a+\widetilde U_2V_b=0\label{eq:null}
\end{equation}
\noindent
holds. If $\sigma_r(C)>0$, the null space of $C_r$ coincides with the $r$-dimensional space spanned by the columns of $V_{\rm small}$. The columns of $(\Phi^{\rm T},-I_r)^{\rm T}$ in Eq.~\eqref{eq:tlsconstraint} also belong to this null space, so that they can be written as $\Phi=V_aG$ and $-I_r=V_bG$ with some nonsingular $r\times r$ matrix $G$. The latter gives $G=-V_b^{-1}$, and we obtain

\begin{equation}
\widetilde U_2=\widetilde U_1\Phi_{\rm TLS},\qquad
\boxed{\Phi_{\rm TLS}=-V_aV_b^{-1}}.\label{eq:tlsphi}
\end{equation}
\noindent
This solution exists when $V_b$ is nonsingular. For the uncorrected $C$, in general $CV_{\rm small}\ne0$, and Eq.~\eqref{eq:null} holds for the rank-truncated $C_r$. Substituting the eigenvalues of $\Phi_{\rm TLS}$ into Eq.~\eqref{eq:freq} gives the frequencies and damping rates.

In the numerical calculation, the inverse matrix is not formed explicitly. Setting $\mathbf y=V_b\mathbf w$ in $\Phi_{\rm TLS}\mathbf y=\lambda\mathbf y$, the eigenvalues are obtained directly from the generalized eigenvalue problem $-V_a\mathbf w=\lambda V_b\mathbf w$. For the TLS solution to be uniquely determined, the singular vectors on the signal side and on the correction side must be separated by $\sigma_r(C)>\sigma_{r+1}(C)$. We therefore check the separation of $\sigma_r(C)$ and $\sigma_{r+1}(C)$ and the condition number of $V_b$. When these are ill-conditioned, the TLS estimates also become unstable. In addition, ordinary TLS evaluates the errors with the unweighted Frobenius norm, but the Hankel embedding and the overlap of the rows can introduce correlations in the errors. We therefore do not assume that TLS is always more accurate than LS, and compare the two under the same input conditions.

\subsection{Amplitude fitting and reconstruction of the optical spectrum}\label{sec:fit}
With the frequencies and damping rates obtained from the eigenvalues fixed, the real signal is expressed as

\begin{equation}
x_{\rm fit}(t)=\sum_{j=1}^{p}e^{-\gamma_jt}
\{a_j\cos(\omega_jt)+b_j\sin(\omega_jt)\},\label{eq:fit}
\end{equation}
\noindent
where a negative estimate of $\gamma_j$ is set to zero before the fit, since it would mean a growing component, which a linear response without driving does not have. From here on, therefore, $\gamma_j\ge0$. The amplitudes $a_j,b_j$ are obtained simultaneously by minimizing the residual sum of squares over all samples. A simultaneous fit is used instead of independent projections onto each component, since the basis functions of closely spaced frequencies on a finite interval are generally not orthogonal. In the convention $A_j\cos(\omega_jt+\phi_j)$, $A_j=(a_j^2+b_j^2)^{1/2}$ and $\phi_j=\operatorname{atan2}(-b_j,a_j)$. The frequency estimation by TLS and the amplitude fitting by LS are different stages of the calculation. Since the damping rates are kept in Eq.~\eqref{eq:fit}, a damped oscillation is not forced onto an undamped basis function. With an undamped basis, the mismatch between the model and the data grows with the length of the fitted interval, so that the fitted amplitudes depend on $N$; retaining $\gamma_j$ removes this source of variation.
The induced dipole vanishes immediately after the kick, so that the fit is subject to the equality constraint $x_{\rm fit}(0)=\sum_{j}a_j=0$. The constrained least-squares problem is solved as the Karush--Kuhn--Tucker system obtained with a Lagrange multiplier, and a Tikhonov term $\beta=10^{-8}$ is added to the normal matrix for numerical stability.

The obtained response is substituted into Eq.~\eqref{eq:alpha}. With $s_j=\gamma_j+\eta-i\omega$, the integral of each component is

\begin{equation}
\alpha_{\rm fit}(\omega;\eta)=\frac1k\sum_{j=1}^{p}
\frac{a_js_j+b_j\omega_j}{s_j^2+\omega_j^2},
\qquad \operatorname{Re}s_j>0.\label{eq:alphafit}
\end{equation}
\noindent
Here $\eta>0$ is the convergence factor of Eq.~\eqref{eq:alpha}. Since $\gamma_j\ge0$, the condition $\operatorname{Re}s_j>0$ is satisfied by all components.

Equation~\eqref{eq:alphafit} is the general expression of the polarizability given by the fitted response. In this paper, we use the following simpler form. In the limit $\eta\to0$ and near $\omega\simeq\omega_j$, the sine term of each component in Eq.~\eqref{eq:alphafit} gives a Lorentzian line. We therefore construct the spectrum as
\begin{equation}
S(\omega)=\sum_{j=1}^{p}f_j\,\frac{\gamma_j/\pi}{(\omega-\omega_j)^2+\gamma_j^2},\label{eq:sfit}
\end{equation}
\noindent
in which $f_j$ is the oscillator strength of Eq.~\eqref{eq:fj} and the half width at half maximum of each line is its damping rate $\gamma_j$, not a common broadening chosen for display. For an undamped response, $\gamma_j\to0$ and Eq.~\eqref{eq:sfit} reduces to the stick spectrum with weights $f_j$, which is the form used in our DMD analysis. The cosine term $a_j$ adds a dispersive contribution antisymmetric about $\omega_j$, which is not included in Eq.~\eqref{eq:sfit}. The weight $f_j$ is obtained from the fitted sine amplitude, whereas the intensity of the reference is the peak height of the FT spectrum; the two are defined differently. As in our DMD analysis, we therefore focus on the line positions and use the intensities only as a guide.

\subsection{Relation to DMD and conditions of comparison}\label{sec:dmd}
For the adjacent matrices $X_0$ and $X_1$, which are the Hankel matrix $X$ of Eq.~\eqref{eq:hankel} without its last and first columns, respectively, DMD approximates $X_1\simeq AX_0$~\cite{tu2014}. With $X_0\simeq U_r\Sigma_rV_r^{\rm H}$, the reduced operator is

\begin{equation}
\widetilde A=U_r^{\rm H}X_1V_r\Sigma_r^{-1}.\label{eq:dmd}
\end{equation}
\noindent
ESPRIT, on the other hand, estimates $\Phi$ from the row shift of the signal subspace. The two share a common structure of exponential oscillations, delay embedding, and SVD. Therefore, we do not regard the absence of the constraint of the FT grid as an advantage unique to ESPRIT, and compare the estimates directly under finite data and errors. The difference lies in the shift relation: DMD obtains the operator from the data matrices by LS, whereas ESPRIT solves the shift relation within the subspace, where it can be solved by LS or TLS (Sections~\ref{sec:ls} and \ref{sec:tls}).

Since both methods are based on SVD, both give damping rates as well as frequencies from the eigenvalues, and both can assign linewidths to the spectral lines. In our DMD analysis~\cite{tani2026dmd}, the damping rates were set to zero in the amplitude fit, and the spectrum was represented by sticks; in the present analysis, they are retained (Section~\ref{sec:fit}).

In the comparison, the input interval, time step, preprocessing, and polarization are made the same, and each spectrum is normalized by its maximum in the plotted range; the reference and the short-time FTs are computed with the same window (Section~\ref{sec:conditions}). Together with the peak position error $\delta E_j=|E_j-E_j^{\rm ref}|$, we use the residual $\epsilon_x$ of Eq.~\eqref{eq:epsx} and the appearance of unstable modes; the intensities are compared only as a guide.

\subsection{Computational conditions}\label{sec:conditions}
The target systems are ethylene, benzene, naphthalene, anthracene, and tetracene. To examine the limits of applicability, pyrene, fluorene oligomers (monomer, tetramer, and octamer), and C$_{60}$ were also analyzed. The time step is $\Delta t=0.0544$ a.u.\ ($0.002\,\mathrm{eV}^{-1}$) for all systems. The dipole response of each system has at least 20000 steps, and its first $N$ steps are taken for the analysis. The comparison is centered on $N=5000$ ($T=10\,\mathrm{eV}^{-1}$, FT resolution $2\pi/T=0.63$ eV); $N=1000$ and 2000 are also used as cases with shorter data, $N=3000$--6000 for the $y$ component of ethylene, and $N=10000$ for the overall spectrum of ethylene.

The reference spectrum is the FT of 20000 steps. Every FT, the reference and the short-time ones alike, is computed with the window $w(t)$ of Section~\ref{sec:model}, where $T$ is the length of each time series (20000 steps for the reference and $N$ steps for the short-time FTs); the same processing is applied to all systems. ESPRIT is applied to each polarization component separately. The FT and ESPRIT are therefore compared within the same component (Figs.~\ref{fig:validation}, \ref{fig:acenes}(b), and \ref{fig:doublet}--\ref{fig:resolution}, and Table~\ref{tab:peaks}). The spectra in Figs.~\ref{fig:wide} and \ref{fig:acenes}(a1)--(a4) are sums over the three components, for ESPRIT as well as for the FT.

ESPRIT is applied to the same $n=N+1$ points as the FT, without decimation, so that the two methods use the same data. The window width is $L=\lfloor n/2\rfloor$ ($L=2500$ for $N=5000$), and the rank of each component is varied over $r=16$--256. The residual $\epsilon_x$ of the $x$ component levels off at $r\simeq32$ and does not deteriorate up to $r=256$ (Sections~\ref{sec:validation} and \ref{sec:acenes}); since the figures cover lines up to 13 eV and the two closely spaced lines of ethylene, which need a rank above this point (Sections~\ref{sec:hankel} and \ref{sec:validation}), $r=256$ is shown mainly. For $N=1000$, the largest TLS rank is 249, and $r=248$ is used instead. In the study of the resolution (Section~\ref{sec:resolution}), $r$ is varied from 4 to 256. LS-ESPRIT requires $r\le\min(L-1,K)$, and TLS-ESPRIT additionally requires $L\ge2r+1$ (Section~\ref{sec:tls}). For $L=2500$, the upper limit of the rank is therefore 2499 for LS and 1249 for TLS.
The time series were computed with the same method as in our DMD analysis, with a finer grid and larger simulation boxes: our own real-space finite-difference code on a uniform grid with a spacing of 0.25~\AA{}, the local density approximation with the Ceperley--Alder exchange-correlation energy~\cite{ceperley1980,perdew1981}, and norm-conserving Troullier--Martins pseudopotentials~\cite{troullier1991}. Each molecule was placed at the center of a rectangular box with a vacuum region of at least 3.5~\AA{} between the outermost atoms and the boundary, outside which the wave functions were set to zero. The structures were optimized within the LDA, and the time-evolution operator was evaluated for each time step by a fourth-order Taylor expansion. The delta kick of strength $k=0.01$ a.u.\ was applied separately in the $x$, $y$, and $z$ directions, with the $x$ axis along the long molecular axis.

The MATLAB scripts for the ESPRIT analysis, the resolution tests, and some of the figures were written and run with the assistance of Claude Code (Anthropic) under the direction of the authors, who decided the methods, the conditions, and the criteria.

\begin{table}[t]\caption{Computational conditions. ESPRIT is applied to all $n=N+1$ points without decimation; $L$ is the window width and $r$ the rank of each component. The kick is applied in the $x$, $y$, and $z$ directions. Resolution test: two lines with a known spacing are added to the $x$ component of the response of naphthalene and anthracene, and the smallest spacing that is separated is examined (Section~\ref{sec:resolution}).}\label{tab:conditions}\centering\small\setlength{\tabcolsep}{5pt}
\begin{tabular}{lllll}\toprule
System & $\Delta t$ (a.u.) & Analyzed $N$ & $L$ & $r$\\\midrule
Ethylene & 0.0544 & 1000--10000 & 500--5000 & 16--256\\
Benzene--tetracene & 0.0544 & 1000--5000 & 500--2500 & 16--256\\
Resolution test (two added lines) & 0.0544 & 1000--5000 & 500--2500 & 4--256\\
Pyrene, fluorene, C$_{60}$ & 0.0544 & 5000 & 2500 & 16--256\\\midrule
Kick strength $k$ (a.u.) & \multicolumn{4}{l}{0.01 (common to all systems)}\\
Method & \multicolumn{4}{l}{LDA, TM pseudopotentials, grid 0.25~\AA}\\\bottomrule
\end{tabular}\end{table}

\section{Numerical results and discussion}\label{sec:results}
In this section, we show that ESPRIT resolves lines that the FT of the same data does not. We start from the overall spectrum of ethylene and then examine its low-energy side (Section~\ref{sec:validation}). The lowest bright lines of the acenes from benzene to tetracene follow (Section~\ref{sec:acenes}), and the resolution is then measured with two lines of known spacing added to the actual response (Section~\ref{sec:resolution}). Finally, the limits of applicability and the computational time are discussed (Section~\ref{sec:cost}). Unless otherwise stated, the results are for $N=5000$, $L=2500$, and $r=256$.

\subsection{Ethylene}\label{sec:validation}
\begin{figure}[tbp]\centering
\includegraphics[width=\linewidth]{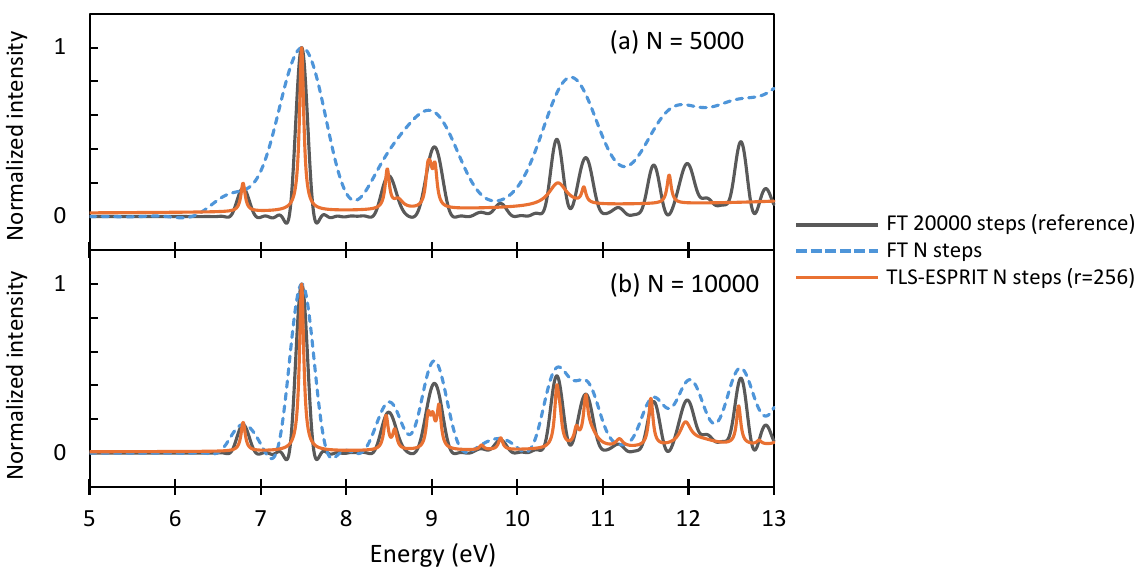}
\caption{Overall spectrum of ethylene (sum of the $x$, $y$, and $z$ components) for (a) $N=5000$ and (b) $N=10000$: the 20000-step FT (reference), the $N$-step FT, and the $N$-step TLS-ESPRIT ($r=256$, $L=\lfloor N/2\rfloor$). The FTs are computed with the window $w(t)$ of Section~\ref{sec:model}, and ESPRIT is applied without a window; each spectrum is normalized by its maximum in the plotted range. Each ESPRIT line has the half width of its damping rate and is drawn with at least 0.03 eV (Section~\ref{sec:validation}).}\label{fig:wide}
\end{figure}

Ethylene has a simple and well-known electronic structure, and we have used it as the first example since the MEM analysis~\cite{toogoshi2014}. Figure~\ref{fig:wide} shows its spectrum from 5 to 13 eV, the range shown in our DMD analysis~\cite{tani2026dmd}. The reference, the FT of 20000 steps, has the strongest peak at 7.48 eV, a weak one at 6.79 eV, and a series of peaks above 8 eV. With 5000 steps (Fig.~\ref{fig:wide}(a)), the FT keeps the overall shape, but every peak is broadened to about $2\pi/T=0.63$ eV. The peak at 6.79 eV becomes a shoulder, the peaks at 8.50 and 9.03 eV merge into one, and so do those at 10.46 and 10.80 eV. ESPRIT applied to the same 5000 steps, component by component, gives lines at each of the four peaks up to 9 eV; the peaks at 8.50 and 9.03 eV each consist of lines of different components.

The ESPRIT spectrum is drawn with a width for each line, which is new in our series of analyses; in DMD, the spectrum was represented by sticks. This is possible because ESPRIT separates the lines more finely than the width of the FT peaks. Each line can then be given the width of its own damping rate without merging with its neighbors, and the sum of the lines is a continuous spectrum that can be compared directly with that of the FT. In drawing the figures, a line with a half width smaller than 0.03 eV is drawn with 0.03 eV, a value fixed in advance to keep the lines from becoming too narrow. This applies only to the drawing. Lines with a negative $f_j$, which have no meaning as absorption, are not plotted. The width also carries information. The strongest line at 7.48 eV is sharp ($\gamma_j<0.01$ eV), whereas the line at 10.47 eV is broad for 5000 steps ($\gamma_j=0.13$ eV). With 10000 steps (Fig.~\ref{fig:wide}(b)), this broad line is replaced by two sharp lines at 10.46 and 10.80 eV. In this case, the large width shows that the lines are not yet resolved.

Above 10 eV, the lines are dense, and 5000 steps are not enough to determine them. With 10000 steps, ESPRIT gives the peaks of the reference up to 12.6 eV. The range over which the spectrum is obtained is thus extended by the total time $T$, and the low-energy side is obtained first.

We now examine the low-energy side, which is related to absorption and emission, in detail. Since the sum in Fig.~\ref{fig:wide} contains lines of different components, the resolution must be compared within one component. The peak at 6.79 eV belongs to the $y$ component and that at 7.48 eV to the $x$ component. Both are isolated in their components, and with 5000 steps both methods give them: ESPRIT within 0.002 eV of the reference and the FT within 0.01 eV (Table~\ref{tab:peaks}). A reference line is regarded here as obtained when an ESPRIT line lies within 0.10 eV of it with a strength of at least 0.05 times the largest in the low-energy window.

\begin{figure}[tbp]\centering
\includegraphics[width=\linewidth]{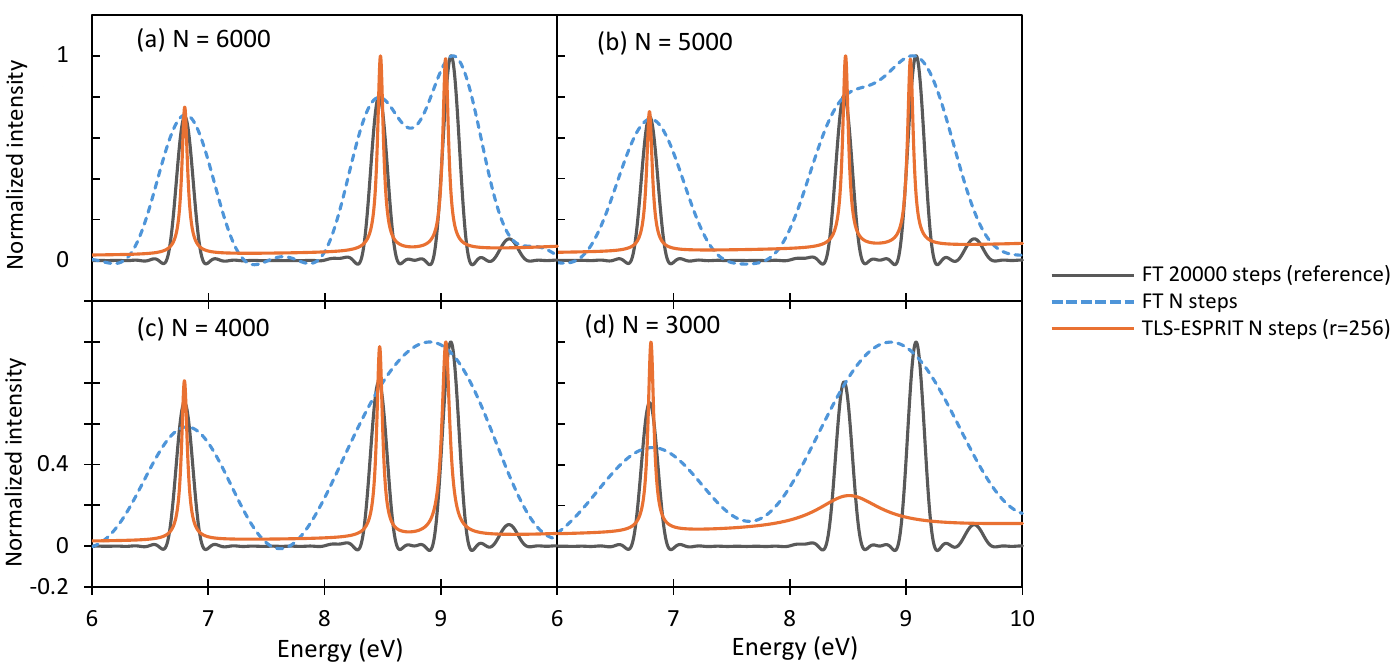}
\caption{Spectrum of the $y$ component of ethylene for the data lengths (a) $N=6000$, (b) 5000, (c) 4000, and (d) 3000: the 20000-step FT (reference), the $N$-step FT, and the $N$-step TLS-ESPRIT ($r=256$, $L=\lfloor N/2\rfloor$). The FTs are computed with the window $w(t)$ of Section~\ref{sec:model}, and ESPRIT is applied without a window; each spectrum is normalized by its maximum in the plotted range. The ESPRIT lines are drawn as in Fig.~\ref{fig:wide}. The two reference lines at 8.47 and 9.09 eV are separated by the FT only in (a), and by TLS-ESPRIT in (a)--(c).}\label{fig:validation}
\end{figure}

The difference appears for close lines. The $y$ component has two lines at 8.47 and 9.09 eV, 0.62 eV apart (Fig.~\ref{fig:validation}). The FT separates them with 6000 steps but gives one broad peak with 5000 steps or less. ESPRIT ($r=256$) separates them with 5000 and 4000 steps as well, within 0.05 eV of the reference. Here the two lines are regarded as separated when both are obtained as distinct lines that meet the criterion of Section~\ref{sec:ls}. With 3000 steps, ESPRIT does not separate them either: one broad line with $\gamma_j=0.34$ eV remains, and a spurious line with a negative strength, which is not plotted, appears near 9.85 eV.

Near this limit, the result depends on the rank. With 6000 steps, the two lines are separated for $r\ge64$. With 5000 steps, two lines are obtained for $r\ge64$, but both meet the criterion only for $r=192$ and 256, and with 4000 steps only $r=256$ gives the separation among the ranks examined. The isolated lines at 6.79 and 7.48 eV, in contrast, change by less than 0.01 eV over $r=16$--256 with 5000 steps. LS-ESPRIT, TLS-ESPRIT, and DMD give the same lines within 0.014 eV for the 5000 steps of ethylene, and for model signals with up to 10\% noise the estimates of LS and TLS differ by at most 0.001 eV. The TLS-ESPRIT results are shown below.

\subsection{Lowest bright excitations of the acenes}\label{sec:acenes}
\begin{figure}[tbp]\centering
\includegraphics[width=\linewidth]{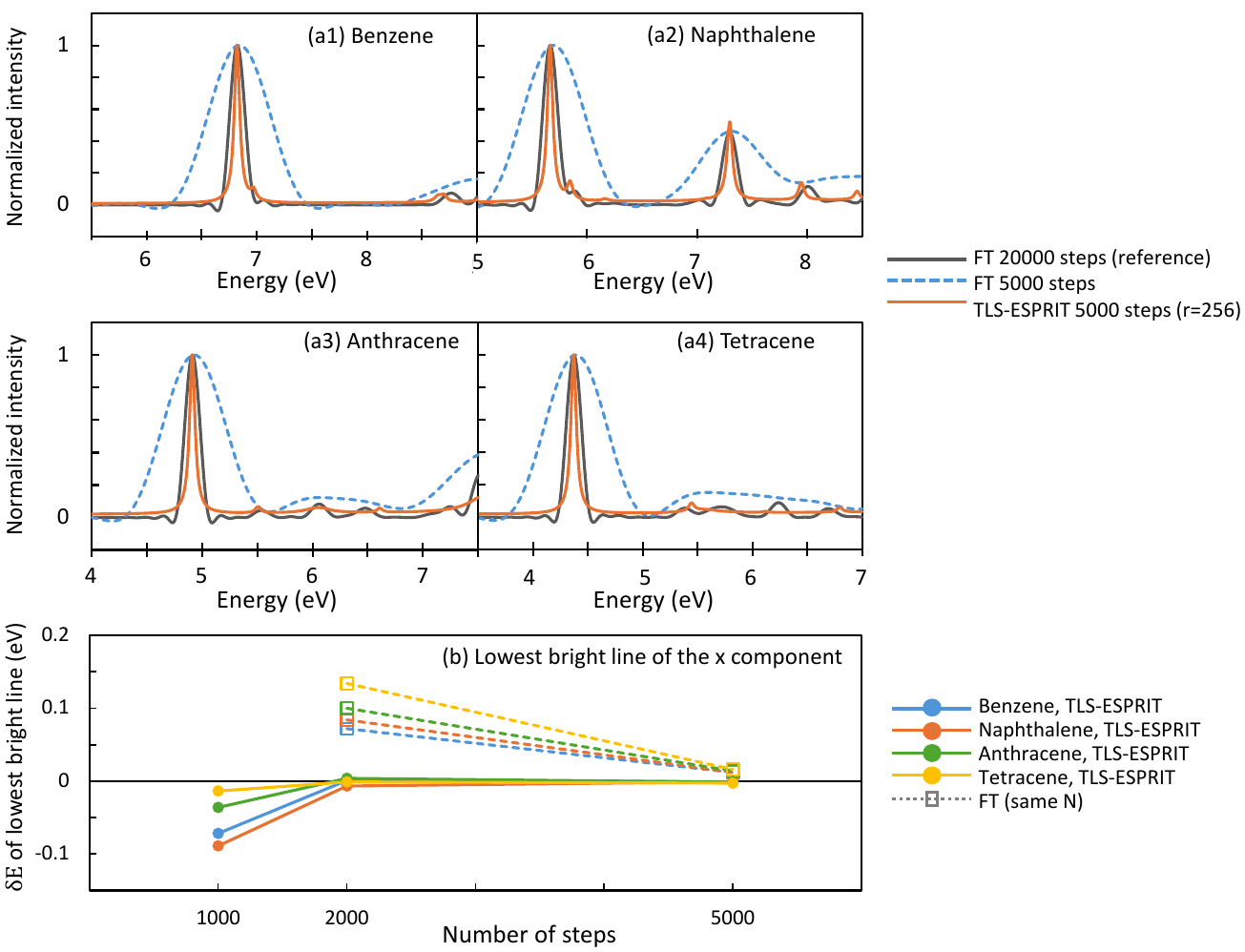}
\caption{(a1)--(a4) Low-energy spectra of benzene to tetracene (sum of the $x$, $y$, and $z$ components); lines and normalization as in Fig.~\ref{fig:wide}. (b) Error $\delta E$ of the energy of the lowest bright line of the $x$ component as a function of the data length $N$. Filled circles: TLS-ESPRIT ($r=256$, and $r=248$ for $N=1000$; $L=\lfloor N/2\rfloor$); open squares: maxima of the FT with the same $N$. The 1000-step FT gives no maximum for any of the molecules.}\label{fig:acenes}
\end{figure}

For benzene, naphthalene, anthracene, and tetracene, ESPRIT with 5000 steps gives the lowest bright line within 0.003 eV of the reference (Table~\ref{tab:peaks}, Fig.~\ref{fig:acenes}(a1)--(a4)). These lines are strong and isolated, and the maxima of the FT also lie within 0.02 eV. Their estimated damping rates are zero within 0.006 eV (Table~\ref{tab:peaks}), so that the widths of these lines in the figures are the minimum half width of 0.03 eV set for display. The FT peaks, however, are broadened by the observation time and the window, of the order of $2\pi/T=0.63$ eV, whereas ESPRIT gives sharp lines. The residual of the $x$ component is $\epsilon_x=0.03$--0.09 for the acenes and 0.09 for ethylene, and has leveled off at this rank; for the $y$ component of ethylene, it is 0.13.

With shorter data, the positions also differ (Fig.~\ref{fig:acenes}(b)). For 2000 steps, ESPRIT gives the lowest bright line of the $x$ component within 0.007 eV of the reference, whereas the maxima of the FT are 0.07--0.13 eV away. For 1000 steps, the FT has no maximum, and ESPRIT ($r=248$) gives a line within 0.09 eV for all four molecules. This line, however, is not determined reliably: for benzene, it is missing at $r=32$--128, and at $r=248$ its damping rate is 0.32 eV; for naphthalene and tetracene, the estimated damping rates are $-0.12$ and 0.08 eV, both outside the range of the criterion (Section~\ref{sec:ls}).

\begin{table}[t]\caption{Energies of the two low-energy lines of ethylene and the lowest bright lines of the acenes from the 5000-step FT and TLS-ESPRIT ($r=256$, $L=2500$). All values, including the reference, are those of the polarization component given in the second column. $E^{\rm ref}$ is the 20000-step reference, and $\delta E=E-E^{\rm ref}$. The values in parentheses give the range of $\delta E$ over $r=16$--256. All FTs are computed with the window $w(t)$. The last column gives the damping rates as estimated by Eq.~\eqref{eq:freq}, before negative values are set to zero; the small negative values mean that the damping cannot be distinguished from zero.}\label{tab:peaks}\centering\small\setlength{\tabcolsep}{4pt}
\begin{tabular}{lcrrrr}\toprule
System & & $E^{\rm ref}$ (eV) & $\delta E$ FT (eV) & $\delta E$ ESPRIT (eV) & \shortstack{Estimated\\$\gamma_j$ (eV)}\\\midrule
Ethylene & $y$ & 6.796 & $+0.008$ & $-0.002$ ($-0.009$, $-0.002$) & $0.000$\\
         & $x$ & 7.480 & $+0.010$ & $-0.001$ ($-0.003$, $-0.001$) & $-0.006$\\
Benzene & $x$ & 6.820 & $+0.012$ & $-0.001$ ($-0.009$, $\phantom{-}0.000$) & $-0.004$\\
Naphthalene & $x$ & 5.664 & $+0.012$ & $-0.001$ ($-0.002$, $-0.001$) & $-0.004$\\
Anthracene & $x$ & 4.914 & $+0.014$ & $-0.002$ ($-0.003$, $-0.002$) & $-0.003$\\
Tetracene & $x$ & 4.372 & $+0.016$ & $-0.003$ ($-0.010$, $-0.003$) & $-0.002$\\\bottomrule
\end{tabular}
\end{table}

\subsection{Resolution of two closely spaced lines}\label{sec:resolution}
In actual spectra, the true spacing of close lines is not known. To measure the resolution, we therefore add two lines with a known spacing $\Delta$, $b(\sin\omega_1t+\sin\omega_2t)$ with $\Delta=\hbar(\omega_2-\omega_1)$, to the $x$ component of the response of naphthalene and anthracene. They are centered below the lowest bright line, at 3.5 and 3.0 eV, respectively, and $b$ is 1 or 0.3 times the amplitude of that line. ESPRIT is regarded as having separated the two lines when distinct lines lie within $\min(\Delta/4,0.1\,\mathrm{eV})$ of both added energies, with amplitudes between $0.3b$ and $3b$ and damping rates that meet the criterion of Section~\ref{sec:ls}; for the FT, two maxima must lie within the same tolerance. The spacing is varied from 0.05 to 1.6 eV, in steps of 0.01 eV up to 0.3 eV, 0.02 eV up to 0.8 eV, and 0.05 eV above, and the smallest spacing above which the lines are always separated is taken.

\begin{figure}[tbp]\centering
\includegraphics[width=\linewidth]{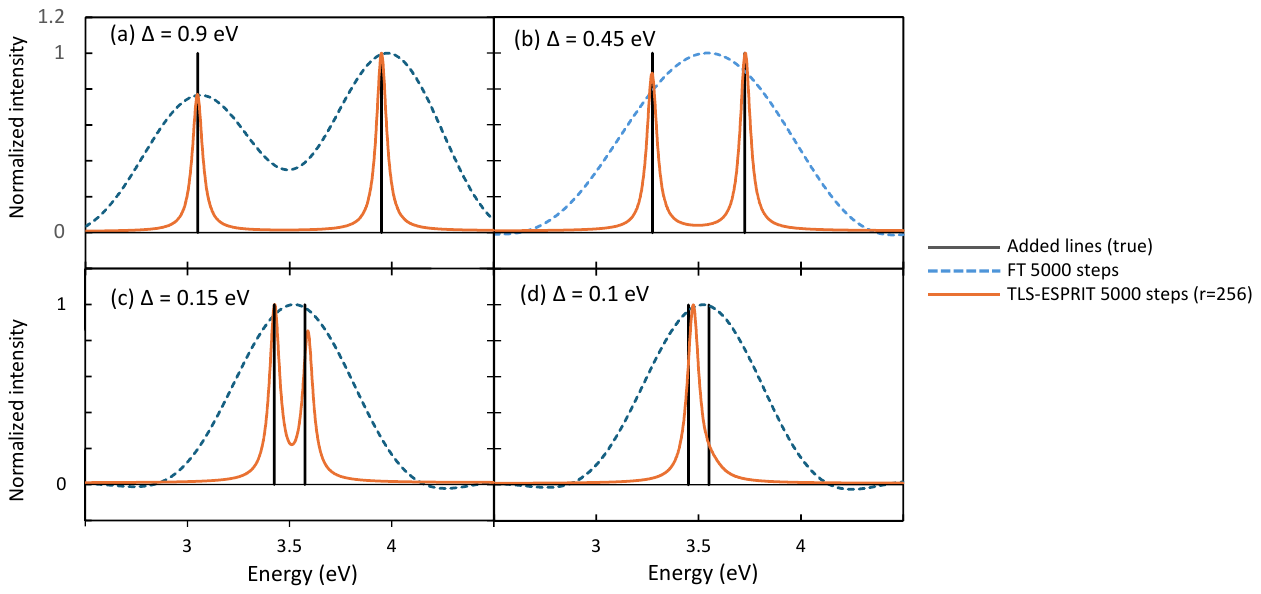}
\caption{Examples of the spectra of naphthalene ($x$ component, $N=5000$) with two lines added at 3.5 eV $\pm\,\Delta/2$ ($b=1$): (a) $\Delta=0.9$ eV, (b) 0.45 eV, (c) 0.15 eV, and (d) 0.1 eV. Vertical lines: energies of the added lines. The FT is computed with the window $w(t)$, and TLS-ESPRIT with $r=256$ and $L=2500$; normalization and display width as in Fig.~\ref{fig:validation}.}\label{fig:doublet}
\end{figure}

For $b=1$ and $r=256$, ESPRIT separates lines 0.11 eV apart in naphthalene and 0.05 eV apart in anthracene, whereas the FT of the same data requires 0.68 eV in both (Table~\ref{tab:resolution}). In naphthalene, the spacing separated by ESPRIT is thus about one sixth of that required by the FT. Figure~\ref{fig:doublet} shows examples: at $\Delta=0.45$ and 0.15 eV, the FT gives one broad peak, whereas ESPRIT gives two lines at the added energies. When only a single line or nothing was added, ESPRIT gave no false separation.

\begin{figure}[tbp]\centering
\includegraphics[width=\linewidth]{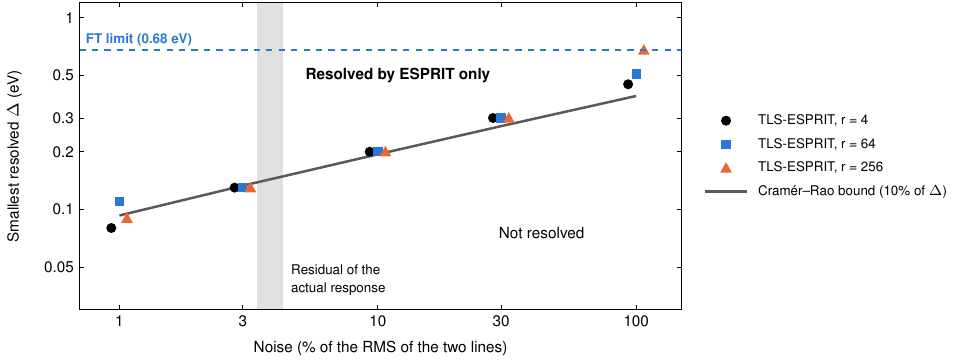}
\caption{Smallest spacing $\Delta$ separated by TLS-ESPRIT for two model lines of equal amplitude with white noise ($N=5000$, $L=2500$), as a function of the noise level. Symbols: the smallest spacing above which the two lines are separated in at least 90\% of 10 realizations, for ranks $r=4$, 64, and 256 (shifted horizontally for clarity). Solid line: spacing at which the Cram\'er--Rao bound of the line energy is 10\% of $\Delta$. Dashed line: smallest spacing separated by the FT. The gray band is the residual of the actual response with two added lines ($b=1$, $r=256$).}\label{fig:noise}
\end{figure}

The resolution of ESPRIT has a lower limit set by noise. Figure~\ref{fig:noise} shows the smallest spacing at which two model lines with white noise are separated. This limit increases with the noise, from about 0.1 eV for 1\% noise to 0.2 eV for 10\% and 0.3 eV for 30\%, where the noise is given by its root-mean-square value relative to that of the two lines. It is close to the spacing at which the Cram\'er--Rao bound is 10\% of $\Delta$, and up to 30\% noise it hardly depends on the rank. In the actual response, the part not reproduced by the estimated lines plays the role of the noise. Its root-mean-square value is 3--4\% of that of the two added lines for $b=1$ and 11--14\% for $b=0.3$, which corresponds to limits of about 0.14 and 0.2 eV. Since this part is not white noise, these are estimates of the order of magnitude. The value of 0.11 eV for naphthalene is close to this estimate. The smaller values for anthracene (Table~\ref{tab:resolution}) are not obtained at all ranks, as shown next, and we do not regard them as the resolution of the method.

\begin{figure}[tbp]\centering
\includegraphics[width=\linewidth]{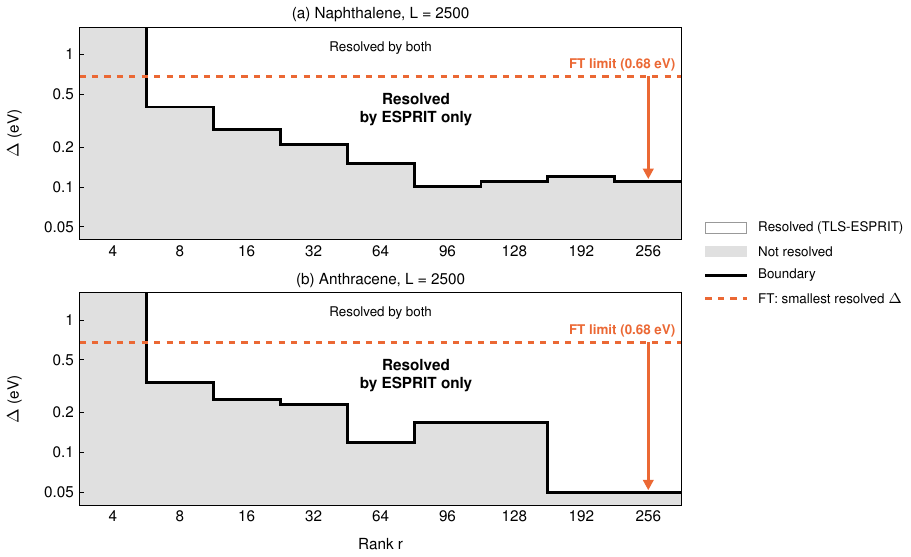}
\caption{Separation of two lines added to the actual response ($N=5000$, $x$ component, $b=1$, TLS-ESPRIT), with the criterion of Section~\ref{sec:resolution} (position, amplitude, and damping rate). White: separated (above the dashed line by both the FT and ESPRIT, below it by ESPRIT only); gray: not separated; the solid line is the boundary. Vertical axis: spacing $\Delta$ of the two lines; horizontal axis: rank $r$. (a) Naphthalene and (b) anthracene, $L=2500$. The dashed line is the smallest spacing separated by the FT (0.68 eV), and the arrow shows how far below it ESPRIT separates at $r=256$. The limit set by noise is estimated to be about 0.14 eV (Fig.~\ref{fig:noise}).}\label{fig:resolution}
\end{figure}

To reach this limit, the rank and the window width must be large enough (Fig.~\ref{fig:resolution}). With a small rank, the two lines merge into one. The improvement ends near $r=64$, where the residual $\epsilon_x$ also levels off; for $r=64$--256, the smallest separated spacing varies without a trend, between 0.10 and 0.15 eV in naphthalene and between 0.05 and 0.17 eV in anthracene. With a window of one eighth of the data ($L=625$), the two lines were not separated at any spacing. The total time is also essential: for 1000 and 2000 steps, neither ESPRIT nor the FT separated the two lines in the actual response, although ESPRIT separates them at 0.05 eV when they are alone and free of noise.

\begin{table}[t]\caption{Separation of two lines with the actual response as background ($N=5000$, $L=2500$, $x$ component). Smallest spacing $\Delta$ (eV) separated by ESPRIT with $r=256$ and by the FT with the window $w(t)$. $b$ is the amplitude of the added lines relative to that of the lowest bright line. Noise limit: estimate from two model lines with white noise of the size of the residual (Fig.~\ref{fig:noise}); values well below it are not regarded as the resolution of the method.}\label{tab:resolution}\centering\small
\begin{tabular}{lcccc}\toprule
 & \multicolumn{2}{c}{Naphthalene} & \multicolumn{2}{c}{Anthracene}\\
Method & $b=1$ & $b=0.3$ & $b=1$ & $b=0.3$\\\midrule
FT & 0.68 & 0.68 & 0.68 & 0.68\\
TLS-ESPRIT & 0.11 & 0.18 & 0.05 & 0.07\\
LS-ESPRIT & 0.15 & 0.22 & 0.05 & 0.07\\\midrule
Noise limit & 0.14 & 0.2 & 0.14 & 0.2\\\bottomrule
\end{tabular}\end{table}

\subsection{Limits of applicability and computational time}\label{sec:cost}
Whether a peak is obtained is determined by three quantities: the total time $T$, the window width $L$, and the rank $r$. The total time sets how many lines the data can determine. The window width sets the part of the observation time covered by each delay vector and the largest rank that can be used. The rank sets how many components are retained. A strong, isolated line is obtained even with a short $T$ and a small $r$, whereas weak lines and closely spaced lines need a larger $r$, and an $L$ that allows it. When $T$ is too short, however, they are not obtained reliably at any $r$. With 5000 steps ($T=10\,\mathrm{eV}^{-1}$) and $L=2500$, the lowest bright lines of ethylene and the acenes are obtained over the whole range $r=16$--256. The weaker lines above them, and some low-energy lines of the larger systems, pyrene, the fluorene octamer (two lines 0.18 eV apart, also treated in the MEM study~\cite{toogoshi2014}), and C$_{60}$, are obtained only at some ranks or not at all. The failure is not limited to weak lines. For pyrene and C$_{60}$, even the strongest peaks in the low-energy window, at 5.79 and 5.35 eV, are not obtained at $r=16$--256, except for C$_{60}$ at $r=64$, where the line is 0.07 eV off and its damping rate is 0.21 eV; the 5000-step FT gives no maximum at these peaks either. The peak of pyrene at 5.04 eV, which the 5000-step FT gives within 0.02 eV, is missed by ESPRIT at $r=128$ and 256 and is 0.07 eV off at $r=16$--64; here the FT is the more reliable. For these lines, a longer $T$ is needed.

The limit set by the total time appears in the reproduction of the dipole moment. The first 5000 steps of pyrene ($x$ component) are reproduced from these steps only with $\epsilon_x=0.17$--0.18, even at $r=1248$, close to the largest TLS rank, whereas lines determined from 20000 steps reproduce the same interval with 0.04; for C$_{60}$, the values are 0.19--0.20 and 0.03. The response can thus be represented by a sum of lines, but 5000 steps are not enough to determine all of them. In pyrene, densely spaced lines at 12--40 eV carry about 43\% of the power of the first 5000 steps, and the part that cannot be held disturbs the estimation on the low-energy side.

Two points require care. When the frequencies change in time, the estimation by a stationary finite sum of exponentials can become unstable. Since the estimated damping rates also contain finite-time and numerical errors, their interpretation as lifetimes of electronic excitations requires separate verification.

Most of the computational time is spent on the time evolution. The ESPRIT analysis is short, taking at most a few seconds per component for $N=5000$ on a personal computer (4 s at $r=1248$), so that reducing the number of propagation steps directly reduces the total computational time.

\section{Concluding remarks}\label{sec:conclusion}
In this study, for the short-time dipole response of RT-TDDFT, we presented a procedure of spectrum analysis combining SVD and ESPRIT. The frequencies are obtained from the one-step time shift in the signal subspace of the Hankel matrix, and the rotation matrix is estimated by TLS, which takes into account the errors on both sides. Furthermore, the amplitudes are determined by least-squares fitting with the estimated frequencies and damping rates fixed, and each line of the optical spectrum is given the width of its estimated damping rate. This is possible because ESPRIT separates the lines more finely than the FT, and it gives a continuous spectrum in place of the sticks of our DMD analysis. The retained rank must be chosen appropriately: if it is too small, lines disappear or merge, and if it is too large, noise is taken up as spurious lines; the rank needed depends on the energy range of interest, since the SVD orders the components by their power, and the choice is checked by the reproduction of the original dipole moment; we gave the rank and the reproduction for each result.

For ethylene and the acenes from benzene to tetracene, ESPRIT applied to 5000 steps, the same data as the FT without decimation, gave the lowest bright lines within 0.01 eV of the 20000-step reference. This confirms that the analysis we have carried out with DMD can be carried out in the same way with ESPRIT. In the $y$ component of ethylene, ESPRIT ($r=256$) separated two lines 0.62 eV apart with 4000 and 5000 steps, whereas the FT required 6000 steps. In tests with two added lines, ESPRIT with 5000 steps ($r=256$) separated lines 0.11 eV apart, whereas the FT required 0.68 eV, and ESPRIT gave no false separation in the controls. This spacing is close to the lower limit set by noise, which, for two model lines with white noise, hardly depended on the rank. The reproduction that ESPRIT can reach is limited by the data length: the part of the response of pyrene and C$_{60}$ not reproduced from 5000 steps was reproduced to 3--4\% by lines determined from 20000 steps. For shorter data (1000--2000 steps) and for molecules with many lines at higher energies, this limit, set by the actual response, determines the analysis; for pyrene and C$_{60}$, even the strongest low-energy peaks were not obtained from 5000 steps.

The method adds estimation based on rotational invariance to our research subject of making effective use of finite-time data, which we have pursued from MEM to DMD. Preprocessing that reduces the number of lines in the analyzed band, the automatic selection of the rank, and non-stationary responses are left for future work.

\section*{CRediT authorship contribution statement}
All authors contributed equally to this work. Yasunari Zempo and Satoru S. Kano shared the calculations and the analysis, and checked each other's results.

\section*{Declaration of competing interest}
The authors declare that they have no known competing financial interests or personal relationships that could have appeared to influence the work reported in this paper.

\section*{Data availability}
Data will be made available on request.

\section*{Acknowledgements}
This work was partly supported by the Takahashi Industrial and Economic Research Foundation.

\section*{Declaration of generative AI and AI-assisted technologies in the manuscript preparation process}

During the preparation of this work the authors used Claude Code (Anthropic) in order to translate the manuscript from Japanese into English, draft and revise the text, convert the manuscript to the journal template, and write and run the scripts for the analysis and some of the figures under the direction of the authors. After using this tool, the authors reviewed and edited the content as needed and take full responsibility for the content of the published article.

\setlength{\bibsep}{3pt}
\bibliographystyle{elsarticle-num}
\bibliography{references}
\end{document}